\documentclass[trackchanges]{aastex701}
\usepackage{soul}
\usepackage{amsmath}
\usepackage[normalem]{ulem} % [normalem] 防止 ulem 把 \emph 改成下划线

\begin{document}

\title{Large-sample Statistics of Flares in Eclipse Binaries Based on TESS and Gaia Data}

\author[orcid=0009-0004-8046-1022, gname=Yu-Fei, sname='Chen']{Yu-Fei Chen}
\affiliation{Yunnan Observatories, Kunming 650216, Chinese Academy of Sciences, People's Republic of China}
\affiliation{Key Laboratory of Astroparticle Physics of Yunnan Province, Yunnan University, Kunming 650091, People’s Republic of China}
\email[show]{ychenastro@gmail.com}  

\author[orcid=0009-0009-7581-9209, gname=Sheng-Bang, sname=Qian]{Sheng-Bang Qian} 
\affiliation{Department of Astronomy, School of Physics and Astronomy, Yunnan University, Kunming 650091, People’s Republic of China}
\affiliation{Key Laboratory of Astroparticle Physics of Yunnan Province, Yunnan University, Kunming 650091, People’s Republic of China}
\email{qiansb@ynu.edu.com}

\author[gname=Li-Ying, sname=Zhu]{Li-Ying Zhu}
\affiliation{Yunnan Observatories, Kunming 650216, Chinese Academy of Sciences, People's Republic of China}
\affiliation{University of Chinese Academy of Sciences, No.1 Yanqihu East Rd, Huairou District, Beijing 101408, People’s Republic of China}
\email{zhuly@ynao.ac.cn}

\correspondingauthor{Li-Ying Zhu (e-mail: zhuly@ynao.ac.cn)}

\author[orcid=0000-0002-0395-2205, sname=Zhou, gname=Xiao]{Xiao Zhou}
\affiliation{Yunnan Observatories, Kunming 650216, Chinese Academy of Sciences, People's Republic of China}
\affiliation{University of Chinese Academy of Sciences, No.1 Yanqihu East Rd, Huairou District, Beijing 101408, People’s Republic of China}
\email{zhouxiao@ynao.ac.cn}

\author[orcid=0000-0002-8320-8469, sname=Meng, gname=Fang-Bin]{Fang-Bin Meng}
\affiliation{Yunnan Observatories, Kunming 650216, Chinese Academy of Sciences, People's Republic of China}
\email{mengfangbin@ynao.ac.cn}

\author[sname=Zhao, gname=Er-Gang]{Er-Gang Zhao}
\affiliation{Yunnan Observatories, Kunming 650216, Chinese Academy of Sciences, People's Republic of China}
\affiliation{University of Chinese Academy of Sciences, No.1 Yanqihu East Rd, Huairou District, Beijing 101408, People’s Republic of China}
\email{zergang@ynao.ac.cn}

\begin{abstract}

Stellar flare is one of the most prominent phenomena on the surface of stars that performs profound impact to the space environment, and can not only constrain the stellar magnetic evolution theory but support the survey for livable exoplanet. Limited by the observation, previous research aim on individual flaring stars especially those with super-flares. Here we search flares in a large-scale eclipse binary catalog to check the overall behavior. We constructed a new method to automatically recognize, extract flare signal from light curves base on the adjacent flux difference array and calculate flare energy in terms of the synthetic luminosity of binaries. Utilizing this method, we analyzed 3420 TESS eclipse binaries, 1330 of which return 9090 flare signals. Based on the result we made statistics that show relations between flare behavior and individual component parameters which are obtained from Gaia Dr3. The main conclusion includes: 
1, The flare rate among different spectral types of stars increases from A- to M-types, and over 60\% of M-type stars in binary have flares; 
2, The frequency of flares $dN/dE\sim 1.68 \pm 0.05$, and is similar to the most active G-type dwarfs; 
3, Flares on binaries emit more energy and last longer than those on single stars; 
4, The peak ratio of flares is constrained partly by tidal potential, which may lead to multiple nano-flares causing extended cooling timescale.

\end{abstract}



\section{Introduction} 

Flares were originally noticed on the sun in 1859, September 1st, which is also known as the Carrington Event(\cite{carrington1859description}). Successive explorations uncovered that solar flares are basically results of magnetic activities in the chromosphere of the sun, an outstanding influence of flares to the earth was soon recognized because of several geomagnetic storm events as well. Since then solar physicists was blooming and dynamo theory was found step by step(\cite{parker1955hydromagnetic}\cite{babcock1961topology}\cite{leighton1969magneto}) to explain the solar activities. Dynamo mechanism draws a scene in which convective plasma form kinds of electromagnetic structures and are twisted by differential rotation in the upper solar atmosphere, once they get over a tolerance local magnetic structures will reconnect and release energy rapidly through a wide range of wavelength from radio to hard X-rays. This set of theory has appropriately explained phenomena on solar photosphere such as flares, sunspots and coronal mass emissions(CMEs) therefore become widely accepted. 

Unlike the prominent emission from the sun, negligible stellar flare activities are difficult to detect. The first stellar flare event was caught in 1948 by Joy and Humason(\cite{joy1949observations}), relevant research kept lukewarm due to poor observation condition. After Kepler satellite's establishment(\cite{kepler}), huge amount of precise photometry data raised widespread interests in variables, people started focusing on stellar flare activity and how it correlates to magnetic field and exoplanet evolution. Similar to the sun, there is a close correlation between stellar flares and spots, indicating they have similar mechanism(\cite{okamoto2021statistical}) which indicates a restraint from magnetic force. That is to say, grown magnetic field and strong convection are essential factors for flare generation. Study cases have shown that late-type stars with developed convective layer are more likely to have flares, some of which can generate super flares with high energy up to $10^{39}$ erg(\cite{startling_schaefer2012}), for compare solar flares can only emit energy range of $10^{29}\textendash 10^{32}$ erg.  Although flares have also been found on A-type stars till now, the amplitude is relatively low. For the occurrence of flares, G, K, and M-type stars also account for the vast majority. This may be due to the large amount of late type stars and their lower surface temperatures, which are conducive to flare observation; on the other hand, it may also be due to the fact that low mass stars are more prone to flare activity. Now, advanced telescopes produced a large amount of observational data that provide unprecedented conditions for the study of stellar flares which makes it possible to explore stellar flares in high-resolution. 

The widely distributed binary systems in the universe provide favorable conditions for the study of stellar magnetic activity: on the one hand, the parameters of stars in binary star systems are easier to determine; on the other hand, tidal forces and accretion effects in binary star systems can theoretically accelerate the rotation of stars, and may enhance the activities. Therefore, flares on binaries are particularly valuable to study. Notsu(\cite{notsu2013superflares}) shows that among all observed super flare events, the lower limit of flare occurring probabilities in binaries is $30\%$, which is similar to the proportion of solar-like single stars. It seems that binaries do not show higher flare occurrence, in another word orbital rotation of binaries seems not enhance the magnetic field twisting. Gao(\cite{gao2016white}) analyzed 234 eclipsing binary stars from Kepler mission, of which 66 G-type stars, 69 K-type stars and 7 M-type stars are found to carry flares. These small-sample research gave quite different results, and why doesn't the magnetic field on M-type binaries strengthen flare generation is also doubtful. In this paper, we analyzed sorts of binaries using precise observation data and give a large-sample statistical results.

%% The "ht!" tells LaTeX to put the figure "here" first, at the "top" next
%% and to override the normal way of calculating a float position.
%% The asterisk after "figure" tells the compiler to span multiple columns
%% if a two column style is selected.

\section{Data acquisition}

The Transiting Exoplanet Survey Satellite (TESS, \cite{tessmain}) is an MIT-led NASA mission designed to search for periodic dips in star brightness caused by exoplanets through an all-sky survey. Tess carries 4 cameras equipped with custom $f/1.4$ lenses, each of which has a wide ($24\times 24$ degree) field of view. Red-optical bandpasses covering the wavelength range from about $600\textendash 1000\;nm$ was applied and the CCDs work at a temperature of around $-75^\circ C$, which reduces dark current to a negligible level. Though TESS aims on transiting exoplanets, the abundance of high resolution time series data also provides a good condition for flare research. Based on TESS products, \cite{TESSEBs} have developed a catalog that contains 4584 eclipsing binaries(EBs) which provides LC parameters including orbital period, and the phase, width, and depth of both minima. In this study, we focus on the EBs, and utilize the PDCSAP fluxes of Light Curves(LCs) products which are systematically corrected by the NASA Science Processing Operation Center(SPOC, \cite{SPOC}) so that the instrumental error impacts slightly. Additionally, CROWDSAP (catalogbased
crowding metric) and FLFRCSAP (aperture-flux fraction metric) parameters are checked to select sources with high signal purity.

Gaia project(\cite{gaiamain}) is an mission to chart a three-dimensional map of Galaxy, the Milky Way, in the process revealing the composition, formation and evolution of the Galaxy. Gaia provides unprecedented positional and radial velocity measurements with the accuracies needed to produce a stereoscopic and kinematic census of about one billion stars in our Galaxy and throughout the Local Group. In general, Gaia pipeline treats sources as single stars, but it also estimates parameters of respective components using the Multiple Source Classifier(MSC,\cite{gaia3summ}). Benefited by which, we gathered parameters such as effective temperatures ($T_{eff}$), surface gravities ($\log{g}$) and metal abundance($M/H$) of both components for succeeding calculation.

We did cross-match using TESS EBs catalog(\cite{TESSEBs}) and Gaia Dr3(\cite{gaia3online}) catalog, generating a catalog containing 3420 objects. Treating with objects in our catalog, the masses and radii were estimated using polynomial fitting method according to \cite{torres2010accurate} for calculating the energies of flares, and the error propagation was also included through a Monte Carlo method with arrays sized 100,000.

\begin{figure}[ht]
\centering
\includegraphics[width=0.8\linewidth]{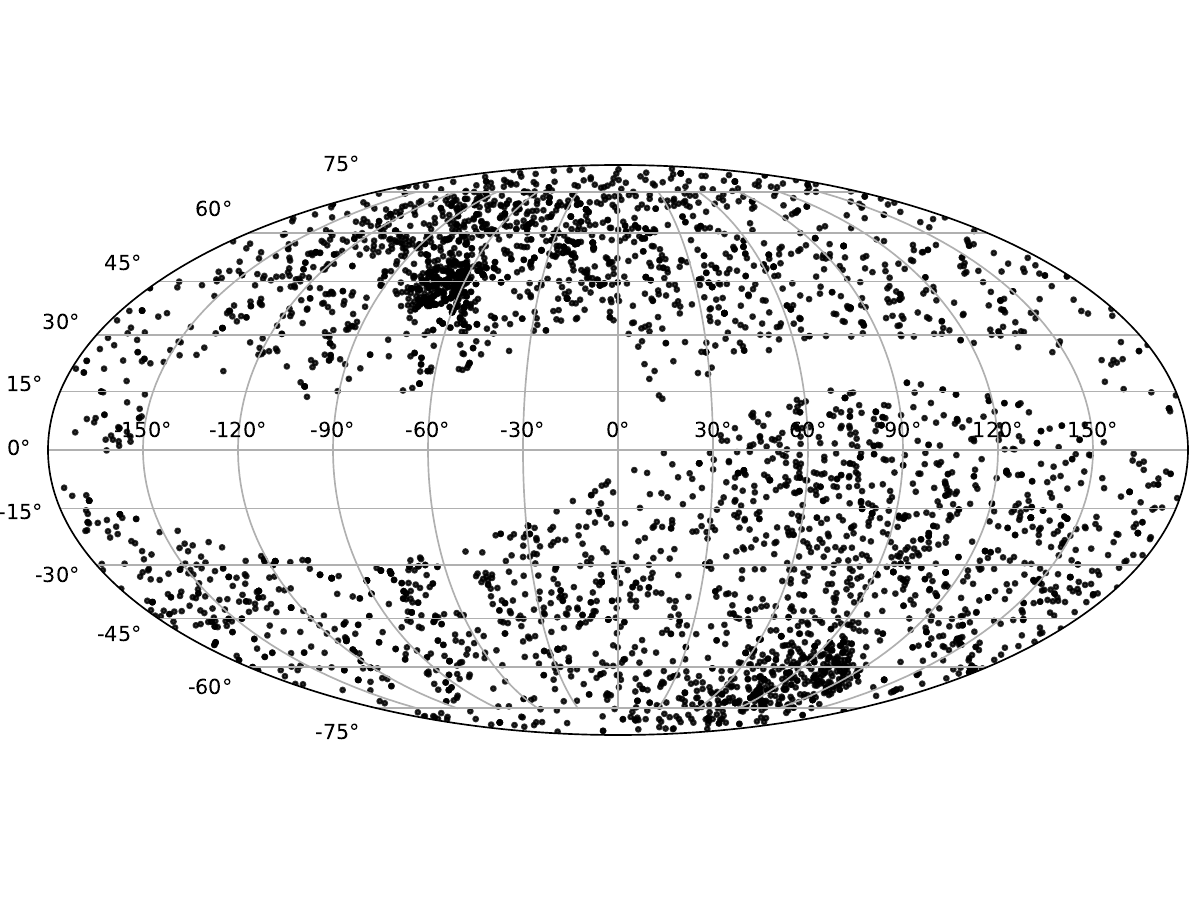}
\caption{\label{fig:object_distribution}Objects distribution}
\end{figure}

\section{Data processing method}
\subsection{Flare signals detecting}

\begin{figure}[ht]
\centering
\includegraphics[width=0.8\linewidth]{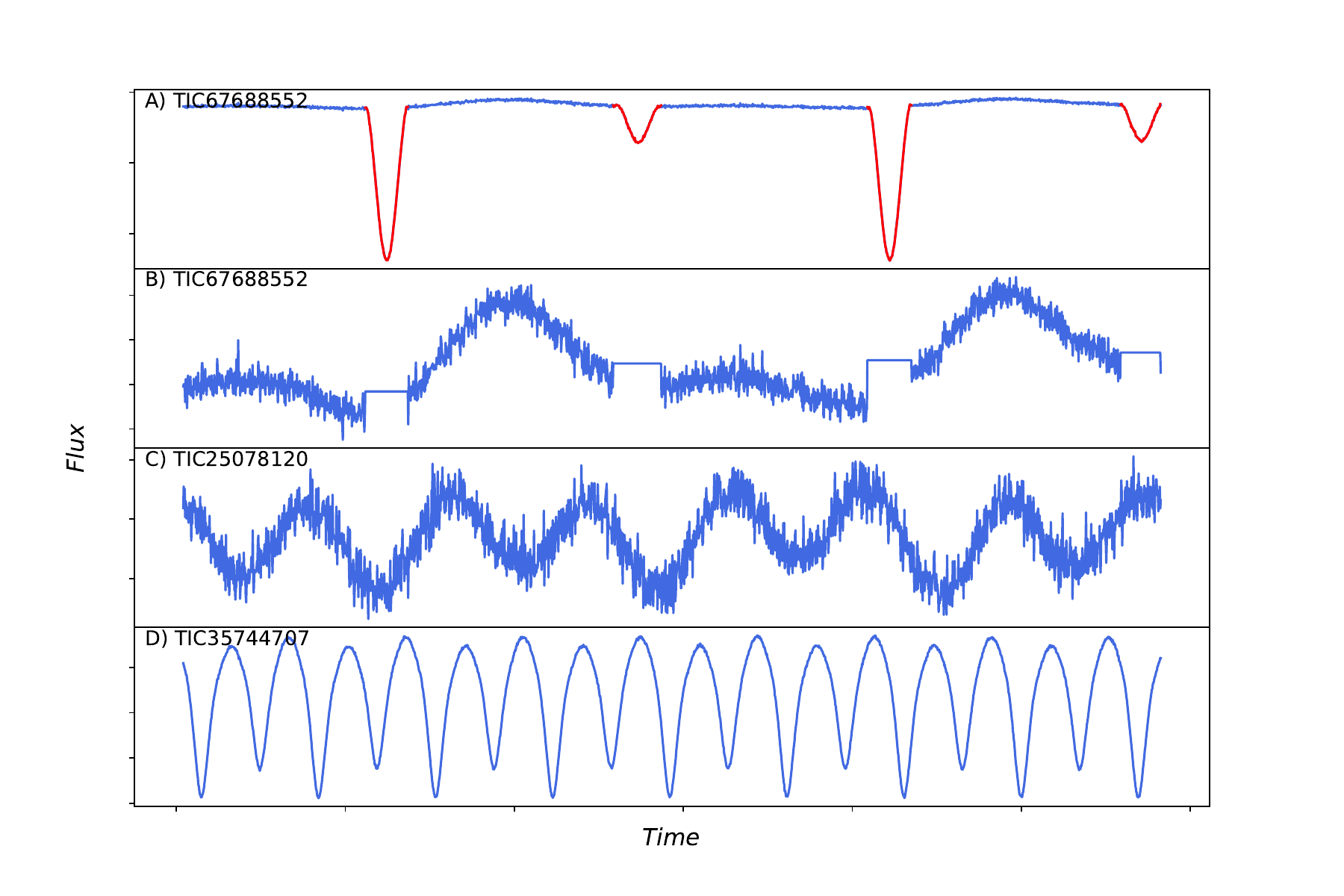}
\caption{\label{fig:deeclipse2} A) LC(Blue line) and detected eclipses(Red Points) of TIC 67688552; B) Signal after the eliminating of eclipses of TIC 67688552 which still contains long-period modulation; C) LC of TIC 25078120; D) LC of TIC 35744707.}
\end{figure}

\begin{figure}[ht]
\centering
\includegraphics[width=0.8\linewidth]{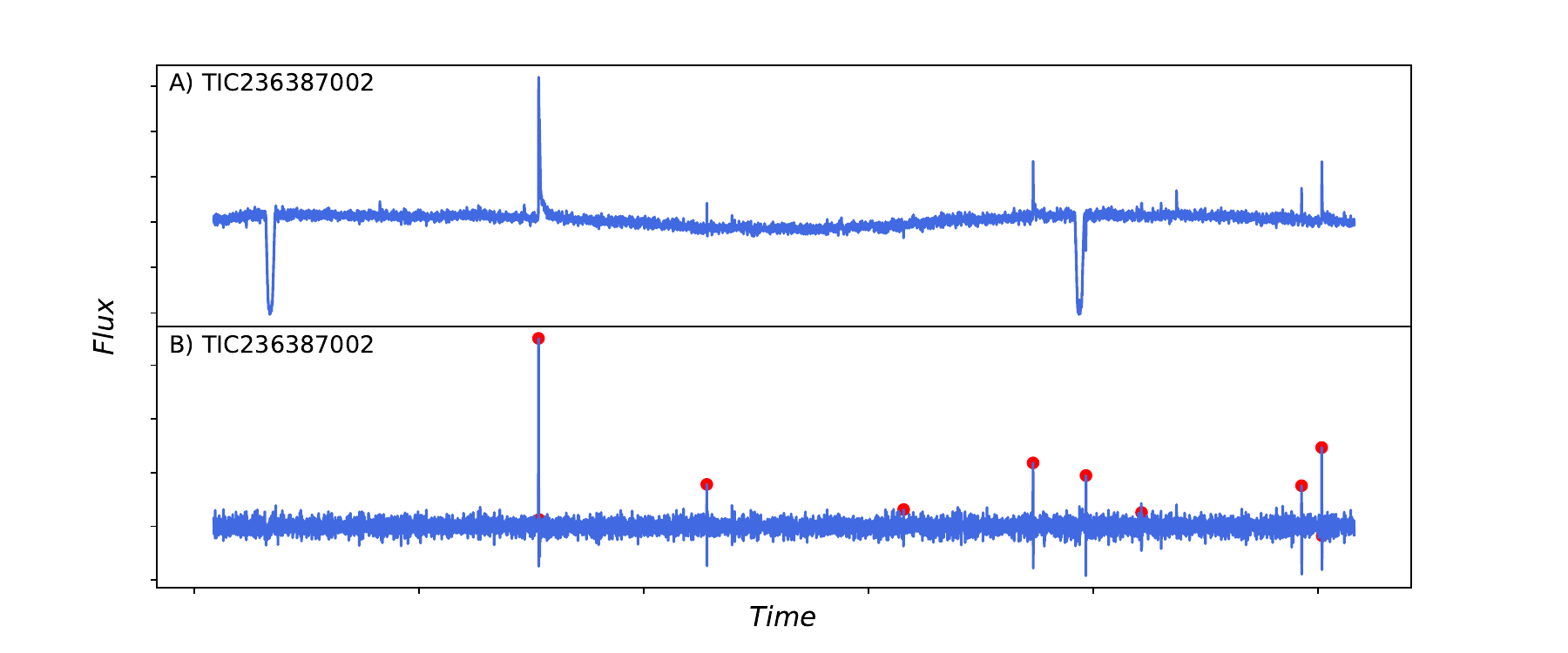}
\caption{\label{fig:diff} A) Raw LC of TIC 236387002; B) Differential subset of TIC 236387002. Red Points are detected potential flare rises.}
\end{figure}

Flare surveys on single stars usually pick outliers on detrended LCs(\cite{Davenport_2016},\cite{Yang_2019}), but on binaries this methodology seems not feasible due to complicated co-evolution modulation. For objects in which components evolve individually, the eclipses was plausibly easy to be identified and eliminated(Figure\ref{fig:deeclipse2}A), but residual ellipsoidal or starspots modulation may still dominate the universal tendency(Figure\ref{fig:deeclipse2}B). As for close binaries, it is impossible to accurately model the background for every objects(Figure\ref{fig:deeclipse2}C, and D) through an universal pipeline. Since then, we innovatively focus on the differential subsets of LCs. The differences between adjacent points naturally flatten noises and lower the amplitudes of eclipse points, and flare points are remained due to their burst characteristics(Figure\ref{fig:diff}). Utilizing the differential subsets, we selected a value of $3\sigma$ as the threshold to detect oddly rising points(\mbox{Figure\ref{fig:diff}B}). Assuming that all these points belong to the rise processes of flares, we traced local minima forward and backward to locate the ends of single flare. 

\begin{figure}[ht]
\centering
\includegraphics[width=0.8\linewidth]{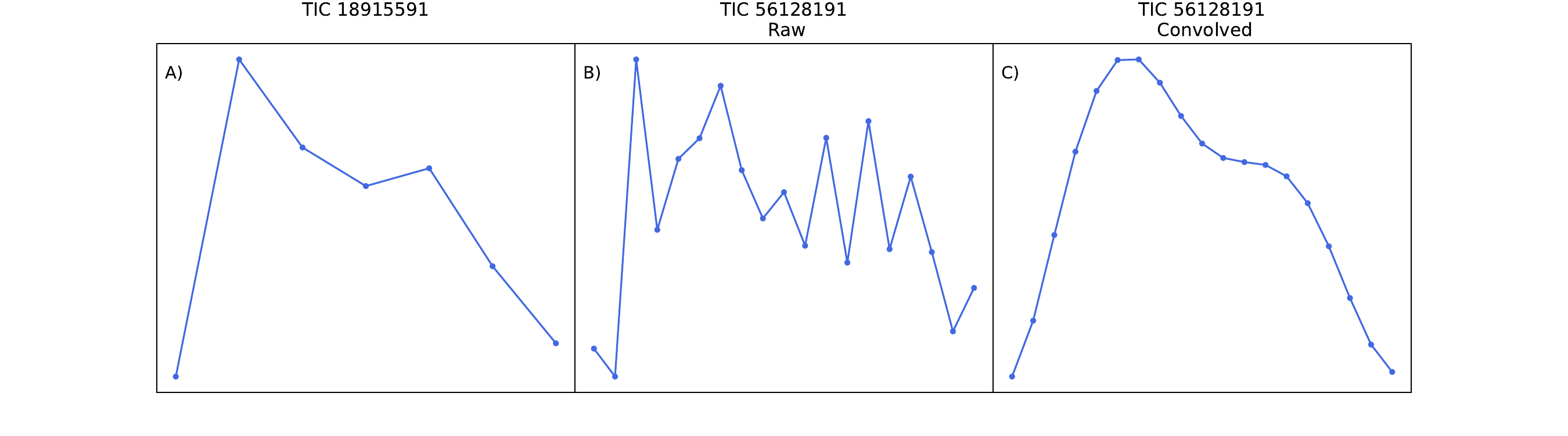}
\caption{\label{fig:convolved_flare}A) Typical flare signal; B) Complex flare signal; C) Gaussian-convolved flare signal.}
\end{figure}

In a morphological consensus, a typical flare signal contains a rapid rise and a relatively long moderate fall(Figure\ref{fig:convolved_flare}A). However, flare signals in real LCs often have complex structures or are interfered by noises(Figure\ref{fig:convolved_flare}B). These make the identification of real ends of flares difficult. Here we conducted Gaussian convolution to raw data, the smoothed data drop most meaningless extrema caused by noise and are utilized to determine flare range(Figure\ref{fig:convolved_flare}C). Considering the probability of flare with complex structure such as double- or even multi-peaks flares, we traced and compared every distance between nearby maxima and minima away from the flare peak. Only when a maximum falls down within a negligible value continuously, it is defined an end of flare. 

After obtaining flare ranges, we turned back to raw data for the purpose of decreasing calculation distortion in extracting flares. To eliminate fake flares caused by special points such as ends of dataset and irregular eclipse, we built a filter that consists of different rules to control the shape of output signals. For instance, the rising and falling time of each signals were measured to ensure candidates rise rapidly and decay slowly, the full width at half maximum(FWHM) was measured to identify background fluctuation, and the amplitude of tail was measured to judge single peak caused by transient cosmic ray. Double ends of each flares were used to linearly fit flux background, then we got the flare flux ratio at every cadences towards star light. 

\subsection{Flare energy calculating}

According to \cite{kretzschmar2011sun}, the visible continuum(white-light) is the majority of flare radiation. The emission between $600\textendash 1000 nm$ that TESS receives is representative to measure the energy of flares. To do this, we need to clarify the spectral emission from stars and the response on the sensor. The widely accepted presumption is that the radiation of late-type stellar flare is similar to blackbody continuum under a temperature of $9000\;K$(\cite{flare9000K}), or some say $10000\;K$(\cite{flare10000K}). Successive calculation does not show great variation using different values, here we choose $10000\;K$.

Under the assumption mentioned above, we follow a set of formula derived by \cite{pietras2022statistical} to calculate flare energy:

\[
E_{flare}=\int_{t_1}^{t_2}L_{flare}dt
\]

where $L_{flare}$ is given by

\[
L_{flare}=\sigma_{SB}T_{flare}^{4}A_{flare}
\]

in which $\sigma_{SB}$ refers to Stefan-Boltzman constant and $A_{flare}$ refers to the area of flare. The flare area is derived through a simple transformation. Consider the fluxes come from flare area: 

\[
F^{'}_{flare}=A_{flare}\int S_{TESS}B_{\lambda(T_{flare})}d\lambda
\], 

where $S_{TESS}$ and $B_\lambda$ refer to TESS spectral response function and Planck function, respectively. For single stars, 

\[
F_{star}^{'}=\pi R_{star}^{2}\int S_{TESS}B_{\lambda(T_{star}})d\lambda,
\]

so we get

\[
 A_{flare}=C_{flare}^{'}\pi R_{star}^{2}\frac{\int S_{TESS}B_{\lambda(T_{star})}d\lambda}{\int S_{TESS}B_{\lambda(T_{flare})}d\lambda}
\]

in which $C_{flare}^{'}=\frac{F_{flare}^{'}}{F_{star}^{'}}$, in another word the ratio of flare flux towards star background light. Here, we further integrate the fluxes come from both components: 

\[
F_{binary}^{'}=F_{prim}^{'}+F_{sec}^{'}
\]

where the $F_{prim}$ and the $F_{sec}$ are the fluxes of the primary and secondary components in the binary. So the area should be

\[
 A_{flare}=\frac{\pi C_{flare}^{'}}{\int S_{TESS}B_{\lambda(T_{flare})}d\lambda}(R_{prim}^{2}\int S_{TESS}B_{\lambda(T_{prim})}d\lambda+R_{sec}^{2}\int S_{TESS}B_{\lambda(T_{sec})}d\lambda).
\]

Theoretically, using integrated background flux yields more accurate result, and as indicated in the equation above, an objective energy is derived that there is no need to consider either the flare is on the primary or on the secondary component. Energy calculated by this way is bolometric. Single-star calculating program was used to estimate the energies of super-flares on TIC 175305230 and TIC 232036408 which are also given by \cite{pietras2022statistical}, and the result is shown below(\ref{tab:calccompare}). Finally, we traversed all of the cross-matched catalog and obtained energy for every detected flares. 

\begin{table}[ht]
\centering
\begin{tabular}{c|c|c}
Object & Energy1(erg) & Energy2(erg) \\\hline
$TIC\;175305230$ & $9.07\times 10^{35}$ & $9.35\times 10^{35}$\\
$TIC\;232036408$ & $5.85\times 10^{35}$ & $5.56\times 10^{35}$\\
\end{tabular}
\caption{\label{tab:calccompare} Comparison of the energy calculating results between \cite{pietras2022statistical}(Energy1) and this paper(Energy2).}
\end{table}

\section{Statistical results}

\begin{figure}[ht]
\centering
\includegraphics[width=0.8\linewidth]{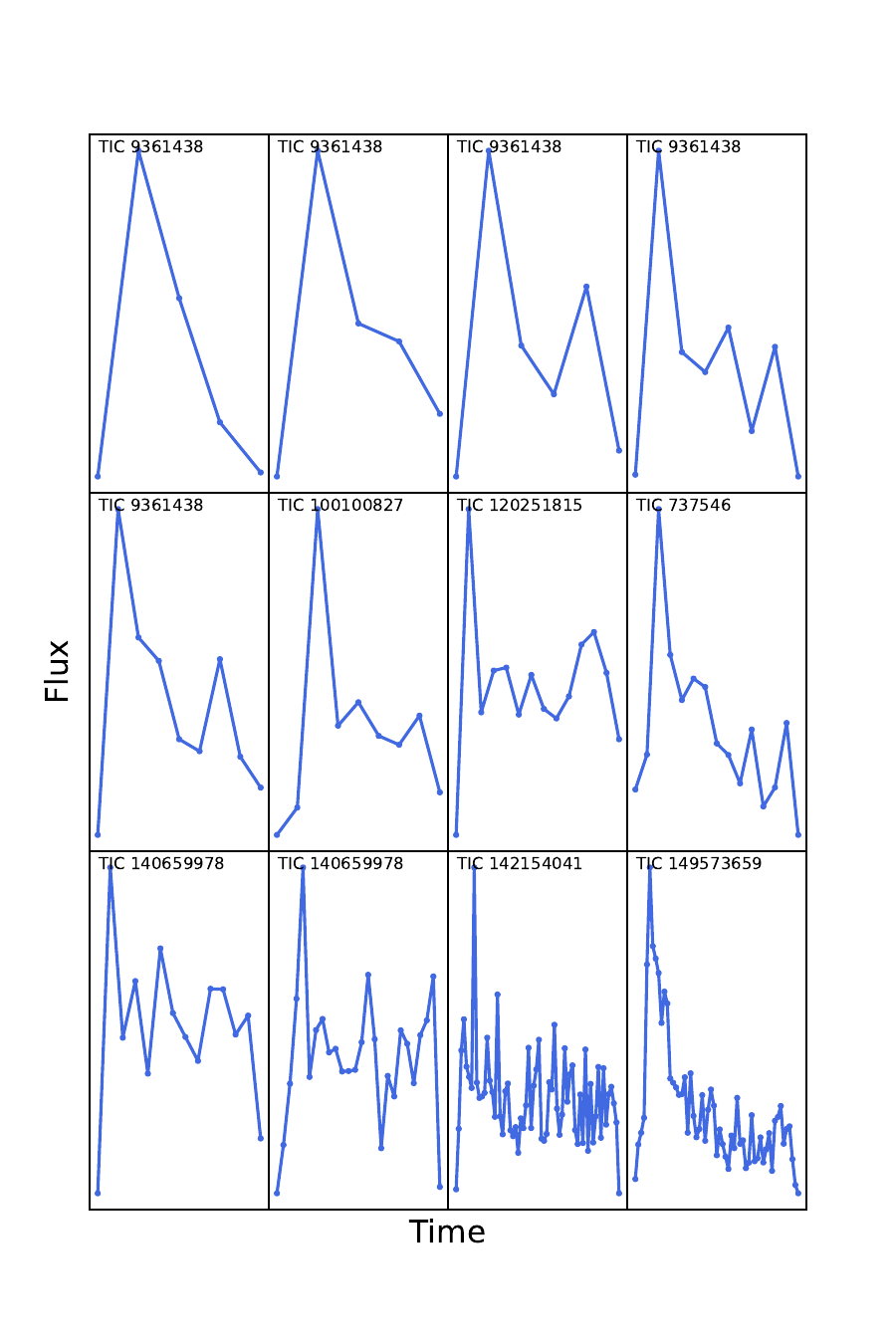}
\caption{\label{fig:sampleflr}Sample flare signals}
\end{figure}

Through the whole 3420 objects, 1330 are found to carry 9090 flare signals in total(Table\ref{tab:flarestats2}), and we calculated their energies. The averaged flare energy reaches to $5.26\times 10^{35}\;erg$, which is accordant to reported by Davenport(\cite{Davenport_2016}). Parts of extracted flare signals are shown below(Figure\ref{fig:sampleflr}).

\begin{table}[ht]
\centering
\begin{tabular}{c|c|c|c|c}
Number & Object & Observed Duration (d) & Flare Count & Total Energy (erg) \\\hline
1 & $TIC\;28449295$ & $17.40$ & $1$ & $1.72\times 10^{35}$ \\
2 & $TIC\;236387002$ & $106.45$ & $16$ & $3.25\times 10^{33}$ \\
3 & $TIC\;441613385$ & $37.70$ & $1$ & $2.74\times 10^{37}$ \\
\dots & \dots & \dots & \dots & \dots \\
1330 & $TIC\;342010156$ & $23.69$ & $2$ & $4.18\times 10^{35}$ \\
Sum & & $4523.32$ & $9090$ & $4.47\times 10^{39}$ \\
\end{tabular}
\caption{\label{tab:flarestats2} Flare statistics}
\end{table}

\begin{figure}[ht]
\centering
\includegraphics[width=0.8\linewidth]{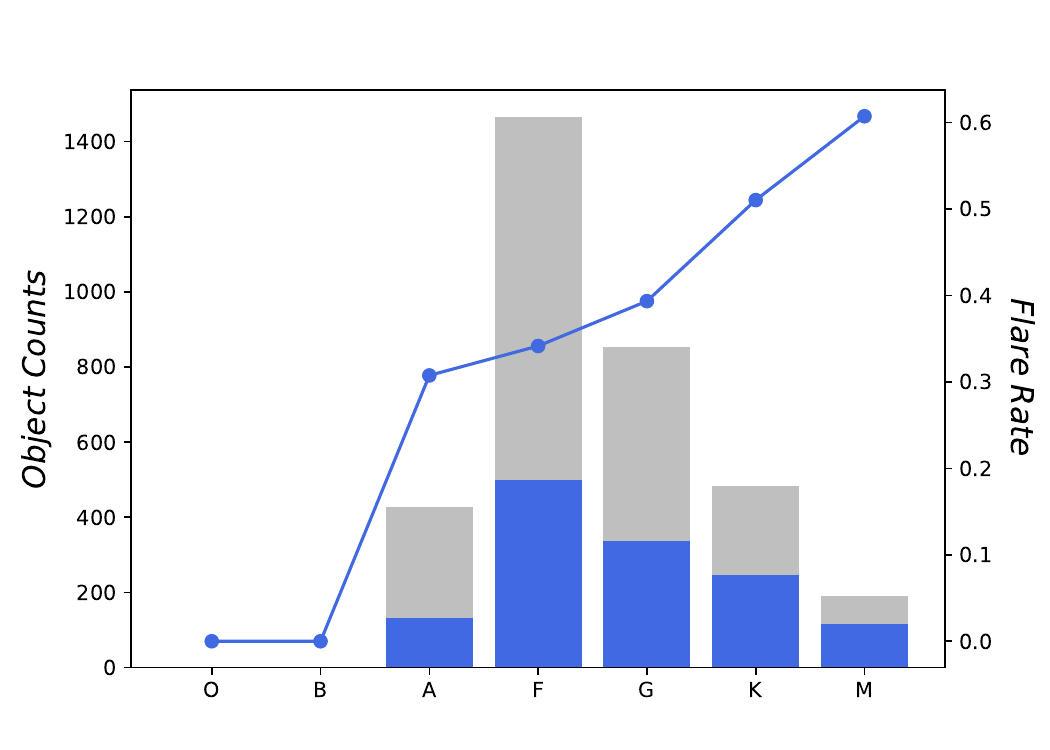}
\caption{\label{fig:typesflare2rev} Ratio of the existence of flare activities among star types. The spectral types are classified using the temperature of primary components. Gray parts represent count of all aiming objects, while blue parts represent objects with flares. The blue points and solid line represent the rate of stars to have flares.}
\end{figure}

Stars that were found to have flares are widespread, occupying almost the whole parameter space in our cross-match catalog(Table\ref{tab:flrpararange2}). Basically, objects in our catalog are solar-like and late-type binaries if use the temperature of primary components. The proportion diagram(\mbox{Figure\ref{fig:typesflare2rev}}) shows that the majority of flaring stars is solar-like system, but late-type binaries are more likely to have flares. The high rate of growing flare for M-type stars is quite comparable to previous research(\cite{gunther2020stellar}), but the other types of stars also appear to be active in binary systems, an overall flare rate of roughly $39\%$ can hardly occur upon single stars. Sample bias may exist since that the TESS EBs catalog contains relatively less late-type stars, but the high flare rate prove that the local atmosphere on late-type stars is actually proper for activities regardless it is single or binary geometry, and this result is valuable for comparing the occurrence of flare on different types of stars.

\begin{table}[ht]
\begin{tabular}{c|c|c|c|c|c}
\centering
 & $Period(d)$ & $T_{eff}(K)$ & $\log{g}(m\;s^{2})$ & $Mass(M_{\odot})$ & $Radius(R_{\odot})$ \\\hline
 Whole catalog & $0.11\textendash 314.62$ & $3010.53\textendash 7995.18$ & $2.60\textendash 5.20$ & $0.33\textendash 3.58$ & $0.27\textendash 9.06$ \\\hline
 Flared Objects & $0.11\textendash 314.62$ & $3018.46\textendash 7995.18$ & $2.60\textendash 5.20$ & $0.33\textendash 2.78$ & $0.28\textendash 8.39$ \\\hline
\end{tabular}
\caption{\label{tab:flrpararange2} Range of properties of flared stars. Period data is from \cite{TESSEBs}, $T_{eff}$ and $\log{g}$ data are from \cite{gaia3online}, $Mass$ and $Radius$ data are derived following \cite{torres2010accurate} with a Monte Carlo treatment as mentioned above. Note that properties of both components in each binary systems are summarized together.}
\end{table}

When plot the objects on an H-R diagram using the temperature of primary component, we found that all of these objects locate near the main-sequence(MS). This sample bias makes it impossible to compare with \cite{Yang_2019}, but we certainly see that most flared objects are on MS. This may be caused by the magnetic field evolution of MS stars.

\begin{figure}[ht]
\centering
\includegraphics[width=0.8\linewidth]{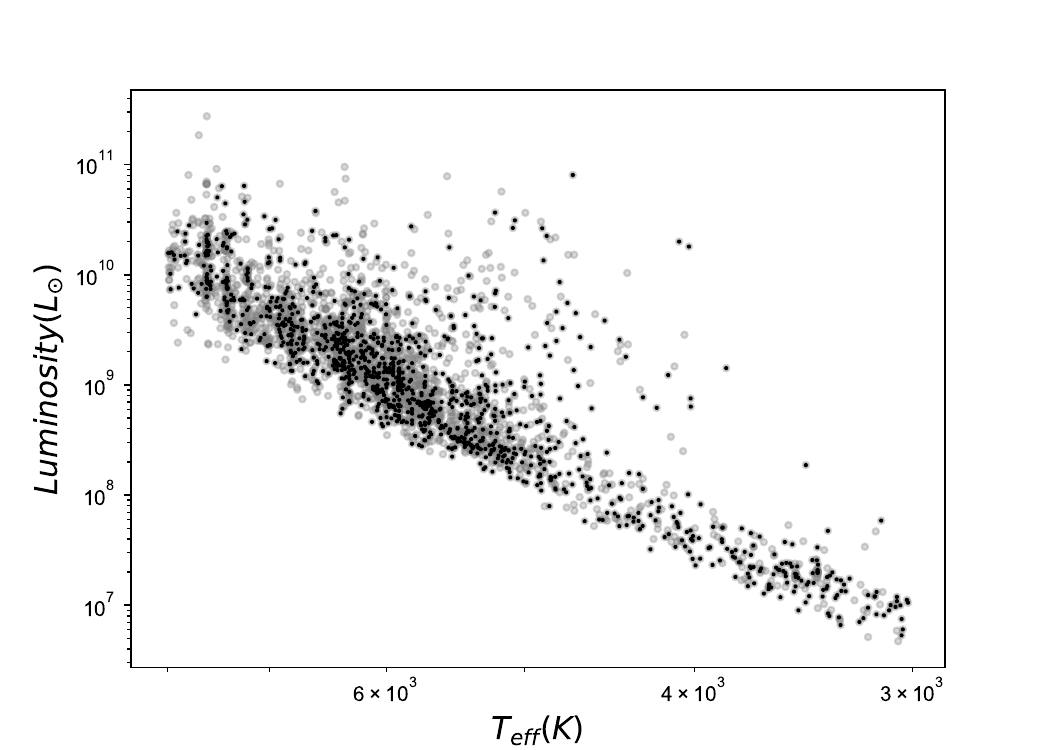}
\caption{\label{fig:lt_hr2} Objects distribution on an H-R Diagram. The luminosity is calculated using the radius and temperature of the primary component, while the temperature belongs to the primary component. Secondary component condition is also calculate and the result is similar. Gray circles represent binaries that have no flare activities, while black dots represent binaries that have flares.}
\end{figure}

\begin{figure}[ht]
\centering
\includegraphics[width=0.8\linewidth]{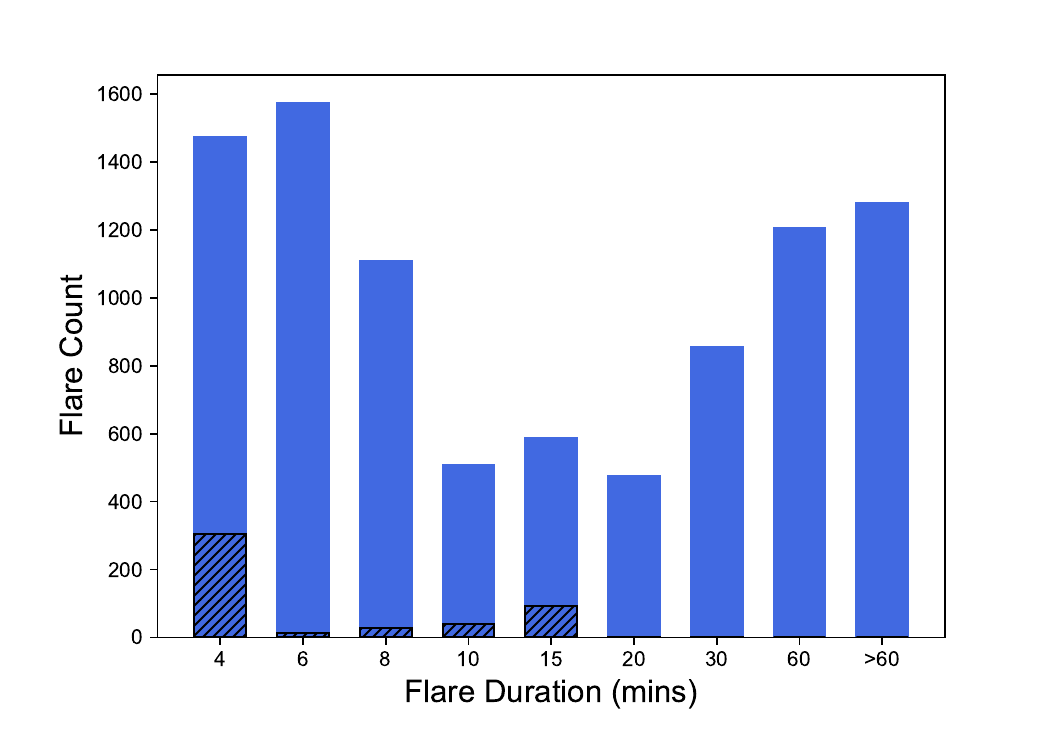}
\caption{\label{fig:flrpoints2} The distribution of flare durations. Regions filled by slash mark the proportion of short flares.}
\end{figure}

Among all of the detected flares, we find they form a concavity on duration distribution plot(Figure\ref{fig:flrpoints2}). Flares last in a range of 10 to 30 minutes are relatively rare, while shorter and longer flares occur more frequently. A controversial issue is short signals. As shown in Figure\ref{fig:flrpoints2}, there are some signals that contain few points less than 8, in other word, shorter than $960\;s$ for TESS long-cadence products and $160\;s$ for TESS short-cadence products. Since these short flare-like signals hardly form typical structures, methods such as 2-gaussian fitting may ignore them directly. However, such short signals indeed rise suddenly over the threshold of $3\sigma$ and decay slowly, so we cannot reject them without effective methods to identify further even through manual review. May the time-resolution is to blame but not the duration. Not to simply abandon them, we chose to keep them for the sake of comparing the result with other research that the high time-resolution data really play a role. Note that the fraction of short flares is not too high, they shall not impact the statistics in a perceptible level. 

\section{Discussion}
\subsection{The behavior of flares}

\begin{figure}[ht]
\centering
\includegraphics[width=0.8\linewidth]{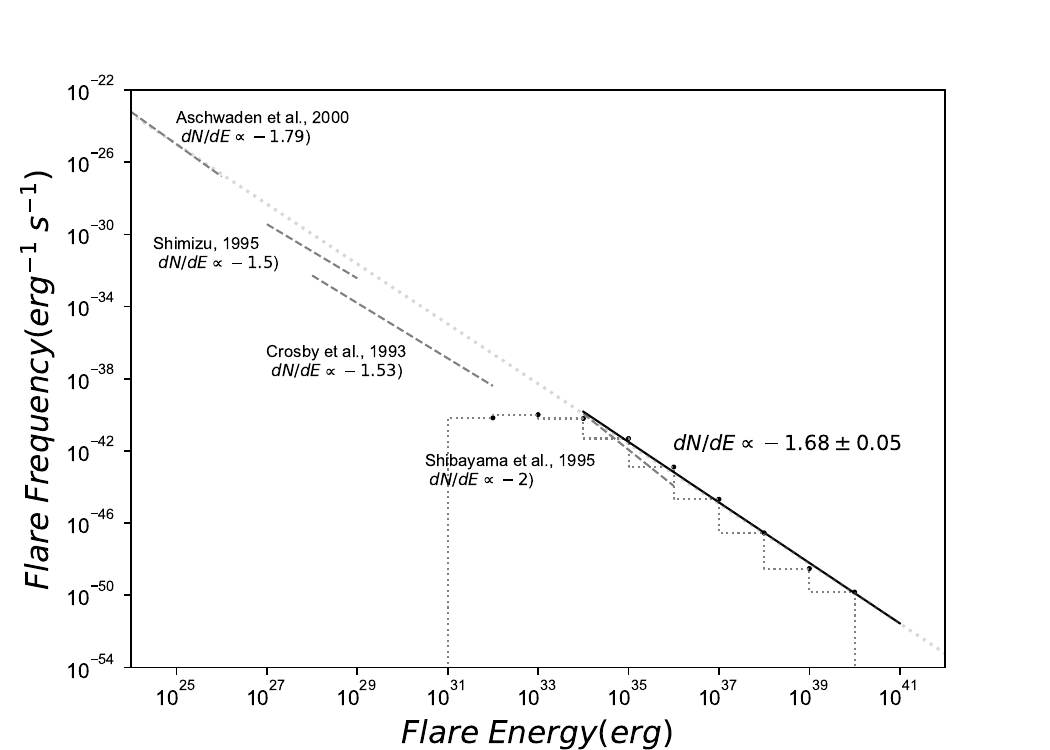}
\caption{\label{fig:freq} The comparison between flare frequency distribution of flares with different levels of energy. The dotted stage represents the distribution of flare frequencies into bins with an interval of 10 times. The solid line represents linear-fitting of the distribution, the dashed lines represent results from \cite{aschwanden2000time}, \cite{shimizu1995energetics}, \cite{crosby1993frequency}, and \cite{shibayama2013superflares}, and the dotted line is a global fitting for reference.}
\end{figure}

Flares are essentially the release of magnetic energy from the corona, so the behavior of which indicates the structural evolution of magnetic field lines(\cite{priest2002magnetic}). And as a matter of course, the occurrence of flares is limited by the magnetic capacity of the coronal layer. \cite{Maehara2015EP&S}) have summarized flare frequencies with different levels of energy, data from different sources illustrates a similar trend that $dN/dE\propto -2 \textendash -1.5$(Figure\ref{fig:freq}). Our result also locates near the line, and the position is slightly higher than previous studies, which means our objects are more active than single stars. Result from \cite{shibayama2013superflares} was derived based on a group of G-dwarfs, here we take the highest slope. In other word, objects in TESS EBs catalog are as active as the most active G-type dwarfs are. Additionally, the slope with a power-law index of $\sim -1.68$ of our result is more gentle, indicating a higher potential for super-flares. Basically, the flare frequencies clarify the consistency from single stars to binary systems, indicating similar mechanism that the re-connecting process releases energy. According to \cite{priest2002magnetic}, the released energy during a flare is not entire free energy stored in the burst structure to conserve the magnetic helicity, so it seems too early to assert that flares on binary are triggered as they are on single stars.

\begin{figure}[ht]
\centering
\includegraphics[width=0.8\linewidth]{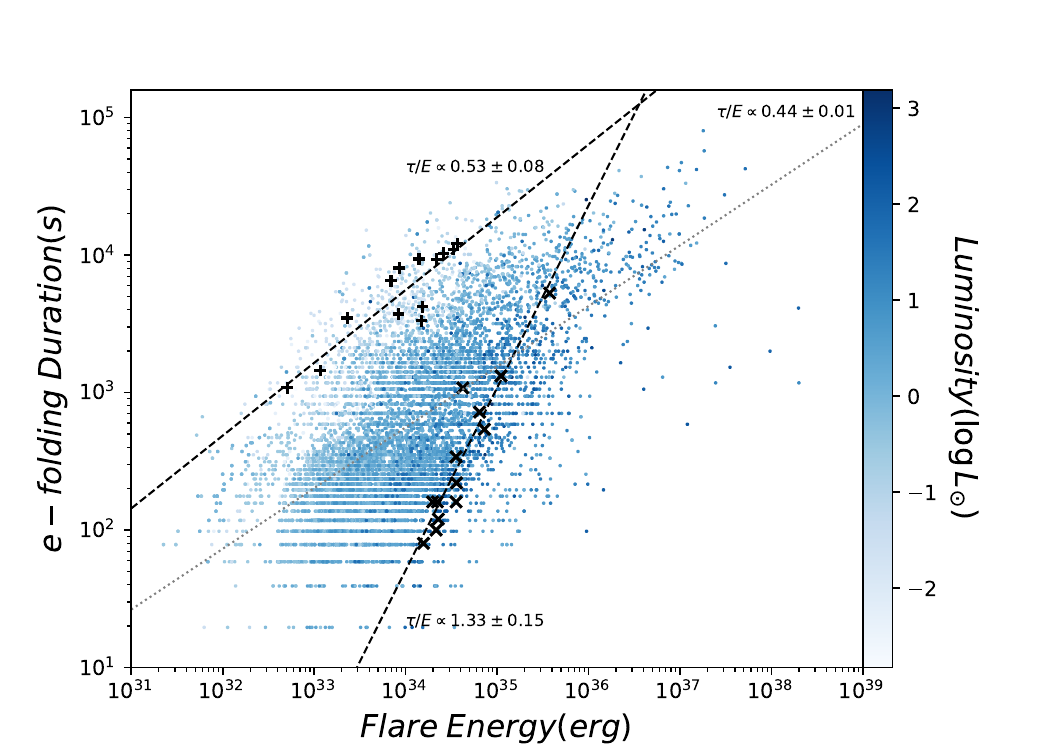}
\caption{\label{fig:te} Relation between decay duration and energy. Blue dots represent all flares with the contour of composite luminosity, and the gray dotted line is linear fitting result. The plus markers represent flares on TIC 292607284 whose primary and secondary components masses are 0.68, and 0.49 respectively, while the times markers represent flares on TIC 350132371 whose primary and secondary components masses are 1.29, and 1.46 respectively. Black dashed lines are linear fitting results for the two groups of flare.}
\end{figure}

Considering with the whole process of single flare event, flares are produced by instant energy release as a result of the break of magnetic loops. The loop heating process is thought to include wave(AC) and impulsive(DC) mechanisms, which rely on Alfv\'{e}n wave, and nano-flare, respectively(\cite{reale2014coronal}). Although different heating ways lead to different rise patterns, it is hard to distinguish in stellar flares under existing observation technology, so the cooling process is frequently concentrated. According to \cite{Maehara2015EP&S}, under an assumption that the flare energy is supplied by near starspot, then

\[
E_{flare} \sim fB^{2}L^{3}
\]

where $f$, $B$, and $L$ represent the fraction of energy released by a flare, the local magnetic field strength, and the scale length of the starspot group, respectively; and

\[
\tau_{flare} \sim L/v_{A}/M_{A}
\]

in which $v_{A}$ represents the Alfv\'{e}n velocity, and the $M_{A}$ represents the non-dimensional reconnection rate. For the same type of MS stars, the $v_{A}$ and $B$ shall not differ much, so 

\[
\tau_{flare} \sim E_{flare}^{1/3},
\]

and the statistics upon super-flares on Kepler G-type stars shows an approximate index of $\sim 0.39$ in a power-law relation. Nevertheless, this relation is likely not suitable for all flares. As shown in Figure\ref{fig:te}, our result globally forms a far more steep slope on the logged duration-energy plot, and the envelope of all flares roughly satisfies:

\[
\tau_{flare} \sim E_{flare}^{1}.
\]

Although host stars distribute from A-type to M-type so the magnetic field strength differs, we found many groups in which flares come from one object that also show similar slope(i.e. TIC 350132371). In fact, these groups differ in the exponent, and even ones show power-law with index near $0.3$ have much longer decay duration. The e-folding time is used so errors inherited from the location of flare tail are excluded. That is, on binary systems, flares tend to cool more slowly than on single stars. Besides, the contour shows a plausible trend that host stars with lower and higher luminosity locate at the left and right wings parallel of the cluster, so the cooling time is seemly not influenced much by host star properties.

The failure of the relation is not unreasonable. The flare energy is exactly supplied by starspots like on single stars as shown in Figure\ref{fig:freq}, but the problem is the coronal structure. For an individual coronal loop, re-connection releases the free energy stored in starspot and magnetic system relaxes, and the out layer cools along. However, when there are multiple re-connections, continuous bursts may sustain the temperature in the corona. As \cite{reale2014coronal} depicted, the global thermodynamic timescale is roughly

\[
\tau_{s} \sim L/\sqrt{T}
\]

under a condition of thermal equilibrium, while impulsive heating is thought to cause it. Though this model is based on X-ray band, the TESS white-light emitting shall follow similar mechanism(\cite{krucker2011high}). The multiple re-connections may result from the zipper effect that magnetic ropes break successively under the constraint of a strip field(\cite{priest2017zipper}). In binary systems, this constraint could be maintained by particular magnetic structure, or more credibly, the geometry such as tidal force and Loche lobe. However, direct evidence is needed.

\subsection{ Flares and host star properties}

\begin{figure}[ht]
\centering
\includegraphics[width=0.8\linewidth]{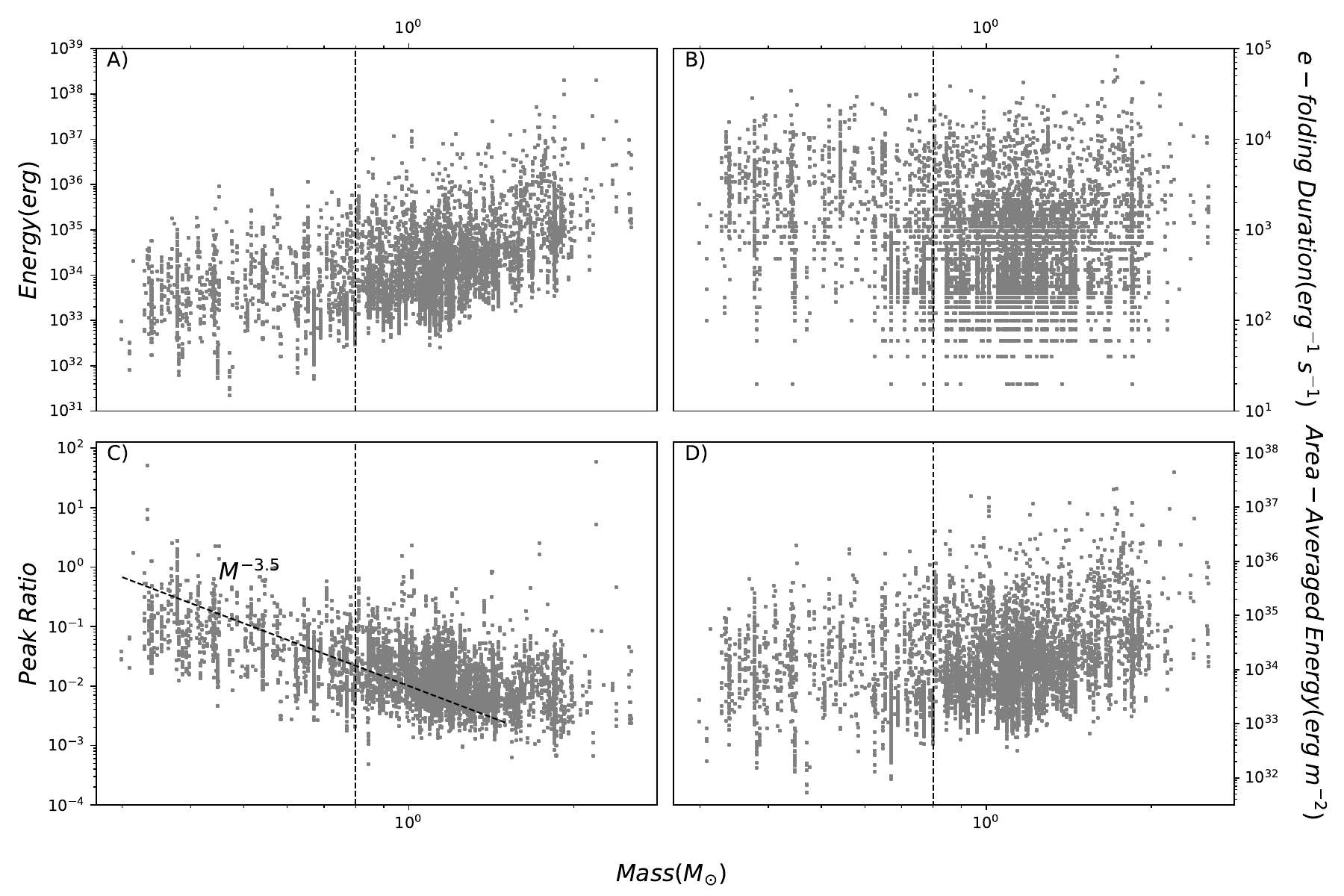}
\caption{\label{fig:multim} Relations between the flare properties and masses of the primary component. The secondary components are also tested and the result is similar. A) Relation between flare energies and host star masses; B) Relation between flare durations and host star masses, while the e-folding time is used to represent decay; C) Relation between flare peak ratios and host star masses, the dotted line is the empirical relation of $\sim M^{-3.5}$ in MS stars; D) Relation between area-averaged flare energies and host star masses.}
\end{figure}

One of the most difficult problems in binary flare study is the synthetic luminosity, photometric observation only produces the mixed light curve but we can hardly distinguish on which component the flares are. Without specific spectral analysis, the properties of each component are also unavailable, making large-sample binary flare study impossible. Benefit from the MSC pipeline of Gaia Dr3 mentioned in the section 2, we fortunately access to the parameters of both components, and are able to unveil the relation between flare behavior and the host star property. We select the energy, the e-folding duration, the peak ratio, and the averaged energy(in unit area) as flare character indicators. The relation between star masses and flares is shown in Figure\ref{fig:multim}. Since the majority of our sample is MS stars, these relations could also be interpreted as relations between flares and radius. Note that we use the primary component properties in this section, and for each figure the secondary component data is also tested resulting in highly similar relations. 

From Figure\ref{fig:multim}, we see that flare energy increases with the mass scales up, the peak ratio(peak luminosity of flares divided by the linear fitting background) decreases instead, while the decaying time keeps stable. Clearly, the duration of flares is not controlled by any of the properties of the host star, so the template of flares still exists in binaries as constructed by \cite{Davenport_2016}. According to \cite{namekata2017statistical}, the duration of white-light flares follows

\[
\tau \sim E^{1/3}B^{-5/3}, 
\]

so under the condition that the magnetic field strength of solar- and late-type stars differs not much, the relation between flare duration and energy conflicts with Figure\ref{fig:te}. After excluding the possibility of influence from host stars, we think some basic assumptions in normal white-light flare duration theory are no longer proper for parts of binary systems. Given that the stored energy for growing flares in starspot $E\sim L^{3}$, if the starspot is forced to expand in 1 dimension that $E\sim L^{1}$, it will suddenly lose most of energy due to the finite star radius, as a result the energy and frequency of flares will drift significantly. Therefore, the energy equation is not the key for solving this conflict, while the probability of multiple re-connection becomes reasonable. 

Another valuable information lays on Figure\ref{fig:multim}C. Actually, the decrease of the peak ratio roughly corresponds to $~M^{-3.5}$, indicating a constant peak luminosity. That is, in the most extreme cases the max power of flares is constrained to a constant which is determined by local conditions such as the Alfv\'{e}n velocity, in other word the local magnetic system reaches a saturated circumstance.

One of the most important recognitions in stellar activity study these year is Rossby number($R_{O}$), the ratio of the rotation period to the convective turnover time($R_{O}=P_{rot}/{\tau_{conv}}$) which refers to the extent that Coriolis force influences convective eddies. Generally, the magnetic flux density on the surface of low-mass stars increases linearly with $1/R_{O}$, and becomes saturated below $R_{O}\approx 0.1$(\cite{reiners2012observations}). So basically cooler stars are more active under a certain rotation speed, but the rotation is also braked by the effort of magnetic wind. 

The exploration around $R_{O}$ gives us wide view to examine the behavior of flare activities. \cite{RoCalc} have derived an empirical formula for the calculation of convective turnover time that fits stars with masses of $0.09\textendash 1.36\;M_{\odot}$:

\[
\log{\tau_{conv} }=1.16-1.49\log{\frac{M}{M_{\odot}}-0.54\log^{2}{\frac{M}{M_{\odot}}}},
\]

and we thus can estimate $R_{O}$ by

\[
R_{O}=\frac{P_{orb}}{\tau _{conv}}.
\]

\begin{figure}[ht]
\centering
\includegraphics[width=0.8\linewidth]{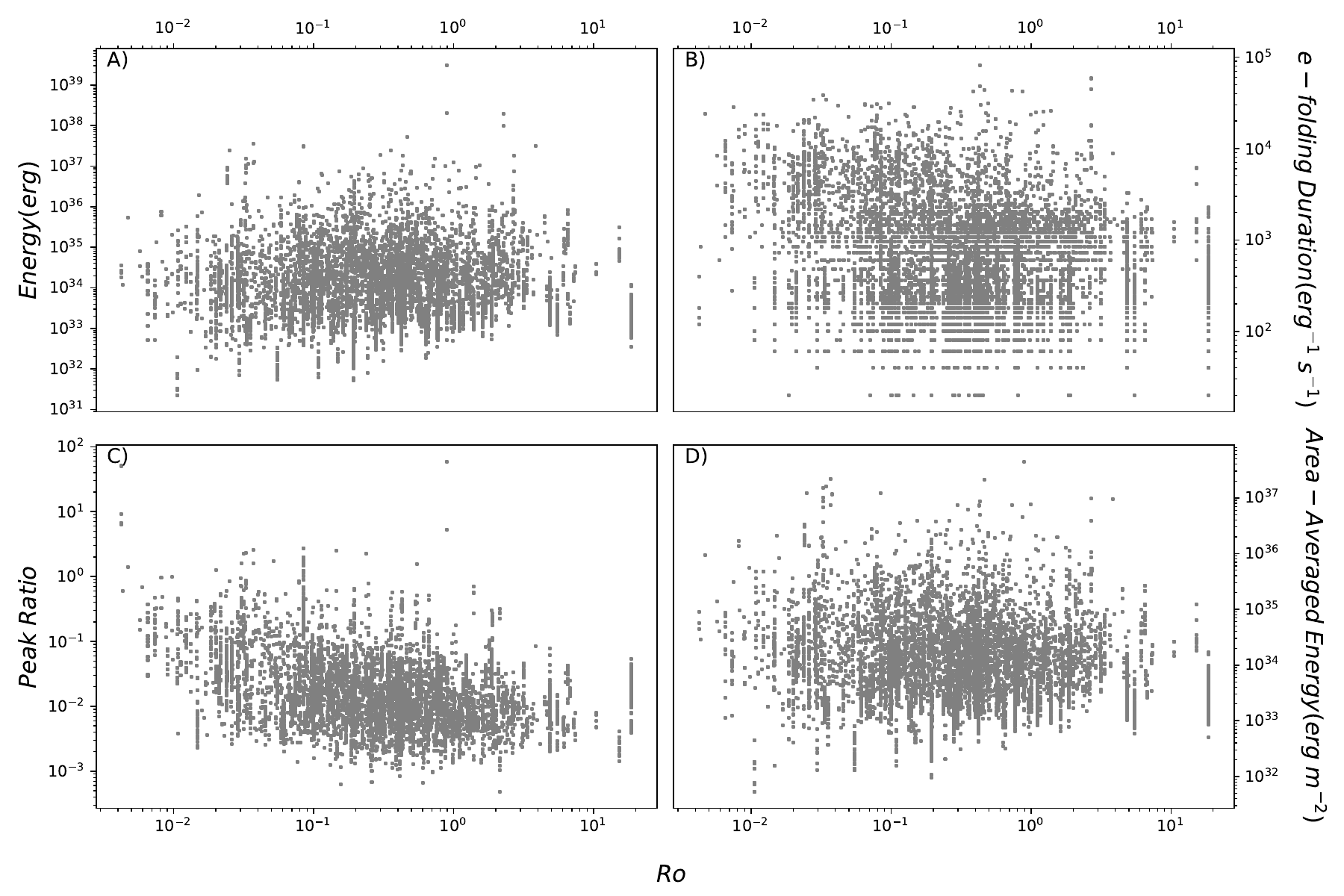}
\caption{\label{fig:multiro} Relations between the flare properties and $R_{O}$ of the primary component. The secondary components are also tested and the result is similar. A) Relation between flare energies and host star $R_{O}$; B) Relation between flare durations and host star $R_{O}$, while the e-folding time is used to represent decay; C) Relation between flare peak ratios and host star $R_{O}$; D) Relation between area-averaged flare energies and host star $R_{O}$.}
\end{figure}

Note here we use $P_{orb}$ to replace $P_{rot}$ assuming a condition of tidal lock. According to \cite{lurie2017tidal}, 79\% of binaries with period $<$ 10 days is synchronously rotating, while in our catalog only 2 objects have period > 10 days. However, the result does not illustrate any pattern. Only slight trend is shown in Figure\ref{fig:multiro}A and C, which may be owing to the coupling with masses. Indeed, this approximate is based on an empirical formula derived from single stars, and the co-evolution may largely change the magnetic structure, so the calculated $R_{O}$ may not be accurate. Nevertheless, if to assume that the $R_{O}$ has been derived correctly, we can come to a conclusion that in binary systems the interaction of components rather than the Coriolis force dominates the convection. Meanwhile, the featureless of $R_{O}$ also rejects the influence of orbital period to flares. Imagine that on the surface of a single star, the magnetic loop is charging by its foot and approach to the criticality. Along with the rotation, the shear accumulates forced by Coriolis force and exceeds the tolerance of the loop, eventually re-connection happens and produces flares. While in binaries, the tidal effect overpasses the Coriolis force and takes over the magnetic structure. Not rely on accidental turbulence, the global sheer under the tidal fluctuation produces more flares as well. Maybe this speculation is rough, but at least we see the $R_{O}$ loses efficiency to an extent in binary systems.

\subsection{ Flares and orbit properties}

One of the most notable features of binaries is their inherent tidal effect. \cite{dunstone2008first} have found that the tidal effect influence few in the structure of magnetic field on HD 155555, and in previous discussion we also found that $R_{O}$ seems not control the performance of flares. However, the exceptional activities on binaries suggest a special mechanism, and we think statistical analysis around the orbit parameters may illustrate a complete view about it. The tidal effect is caused by the gravitational gradient difference during orbiting, and is hard to accurately give. The key point is lack of the eccentricity. Although modeling programs such as \cite{wilson1971realization} and \cite{prvsa2005computational} can accurately derive orbit parameters using MCMC method, the consumption of computing power and time make it difficult to analyses bulk sample. Here, we try to directly estimate the eccentricity. As the deduction raised by \cite{kopal1946introduction}, in eclipsing binaries the observed displacement of minima specifies rigorously

\[
\frac{e\cos{\omega}}{\sqrt{1-e^{2}}}, 
\]

where $e$ is the eccentricity, and $\omega$ is the longitude of periastron. If to assume a common condition that $e\ll 1$, we get

\[
e\cos{\omega}=\frac{\pi}{2}\Delta \phi, 
\]

where $\Delta\phi$ represents the phase difference between minima. Otherwise, when the orbital inclination $i\sim 90^\circ$, 

\[
e\sin{\omega}=\frac{W_{1}-W_{2}}{W_{1}+W_{2}}, 
\]

in which the $W_{1}$ and $W_{2}$ represents the eclipse width respectively. So that the eccentricity is derived as

\[
e =  \sqrt{(\frac{\pi}{2}\Delta\phi)^{2}+(\frac{W_{1}-W_{2}}{W_{1}+W_{2}})^{2}}.
\]

The phase and width of eclipses are given by \cite{TESSEBs}. Due to the complexity of LCs, not every objects have qualified eclipse parameters. With eccentricity, we are also able to estimate the tidal potential. Integrating the tidal acceleration in the radial direction on the primary component, we get the tidal potential

\[
V_{tidal\_1} = \frac{GM_{2}R_{1}^{2}}{d^{3}},
\]

where the subscripts $X_{1}$ and $X_{2}$ represent parameters of the primary and secondary component respectively, and $d$ means the distance between components. The gravity tend to defend tidal force along the opposite direction

\[
V_{g\_1} = \frac{GM_{1}}{R_{1}},
\]

so there is a non-dimensional index

\[
\Pi_{1} =\frac{V_{tidal\_1}}{V_{g\_1}} = (\frac{M_{2}}{M_{1}})(\frac{R_{1}}{d})^{3}
\]

that indicates the relative tidal potential. Along the orbiting, the tidal force reach a peak at the periastron, and at this moment

\[
d = a-c = a(1-e)
\]

where $c$ is the elliptical focus, and $a$ is the length of semi-major axis. Substituting $a$ into Kepler's third law, we rewrite the max tidal potential for the primary component as

\[
\Pi_{1} = (4\pi)^3\frac{M_{2}}{M_{1}(M_{1}+M_{2})}\frac{R_{1}^3}{P^{2}(1-e)^{3}}.
\]

Similarly, 

\[
\Pi_{2} = (4\pi)^3\frac{M_{1}}{M_{2}(M_{1}+M_{2})}\frac{R_{2}^3}{P^{2}(1-e)^{3}}, 
\]

and the sum is 

\[
\Pi_{sys}=\Pi_1+\Pi_2=\frac{1}{(M_1+M_2)P(1-e)}(\frac{M_2}{M_1}R_1^3+\frac{M_1}{M_2}R_2^3).
\]

\begin{figure}[ht]
\centering
\includegraphics[width=0.8\linewidth]{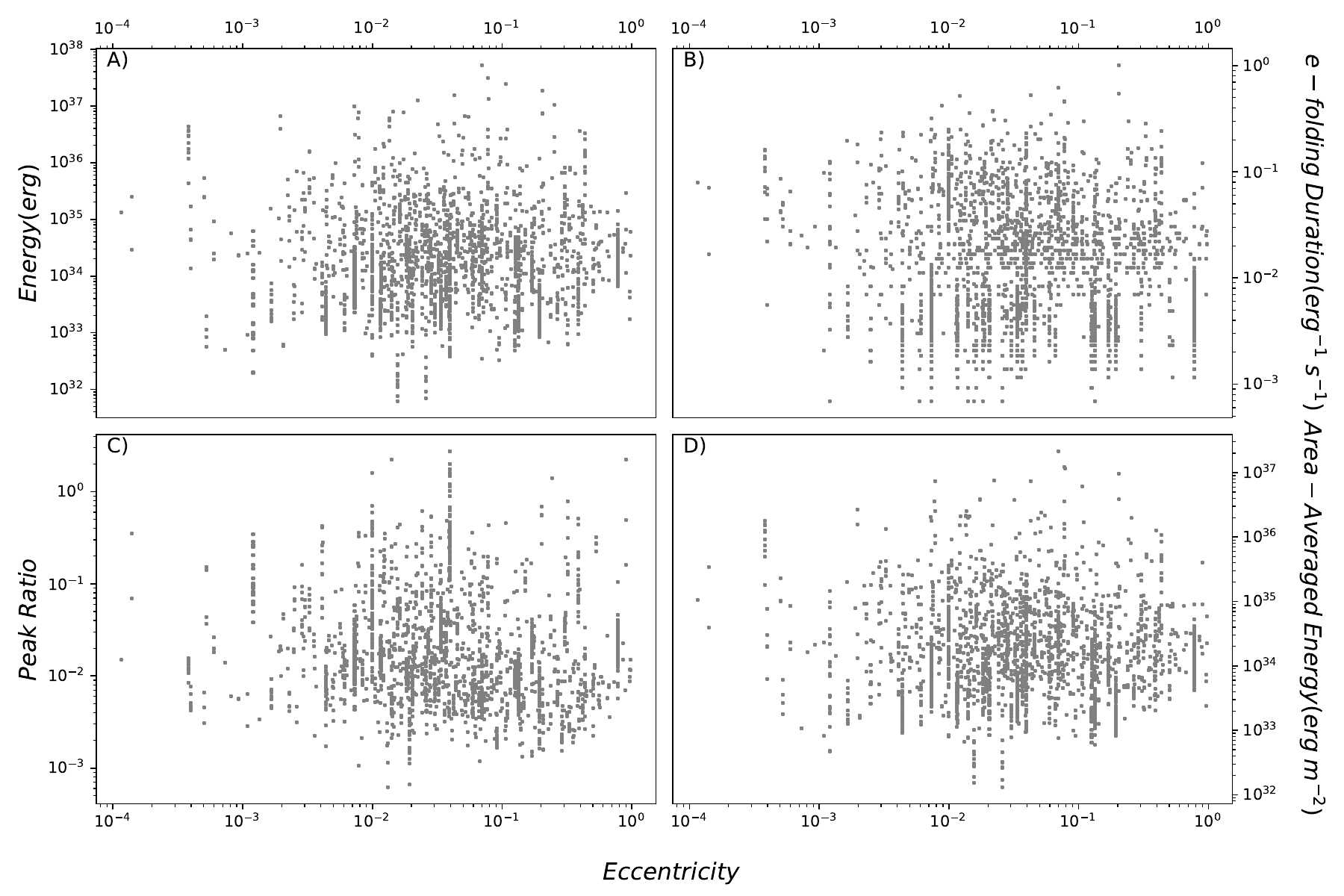}
\caption{\label{fig:multiecc} Relations between the flare properties and the orbital eccentricity. A) Relation between flare energies and eccentricity; B) Relation between flare durations and eccentricity; C) Relation between flare peak ratios and eccentricity; D) Relation between area-averaged flare energies and eccentricity.}
\end{figure}

\begin{figure}[ht]
\centering
\includegraphics[width=0.8\linewidth]{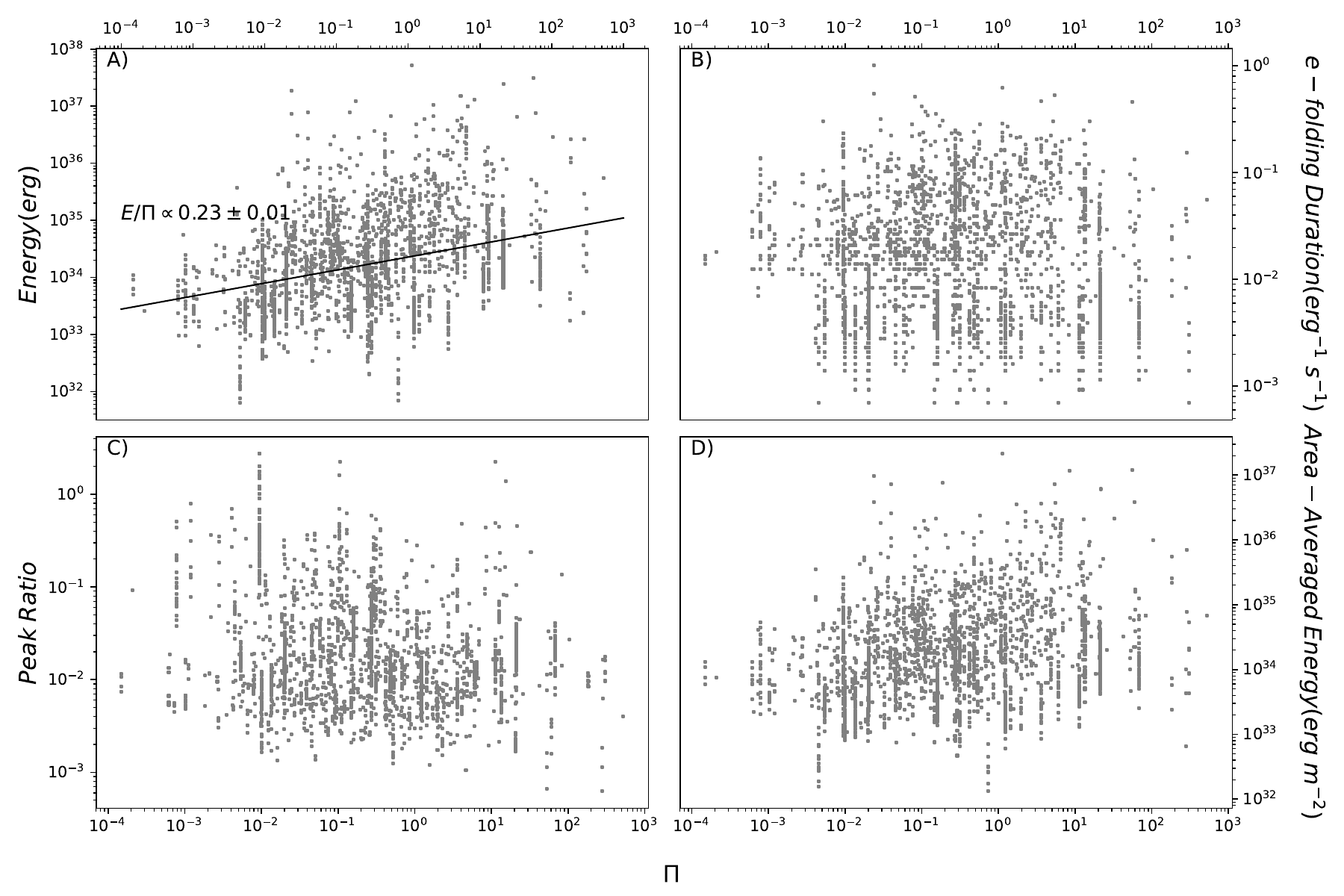}
\caption{\label{fig:multipi} Relations between the flare properties and the tidal effect. A) Relation between flare energies and system tidal potential while the solid line is simple linear fitting for reference; B) Relation between flare durations and system tidal potential; C) Relation between flare peak ratios and system tidal potential; D) Relation between area-averaged flare energies and system tidal potential.}
\end{figure}

The flare behavior corresponding to eccentricity and tidal potential is shown in Figure\ref{fig:multiecc} and Figure\ref{fig:multipi}.

As we can see, the individual eccentricity seems hardly influence the distribution of flares(Figure\ref{fig:multiecc}), while the max tidal potential matters(Figure\ref{fig:multipi}). Actually, the slight rise of the energy in Figure\ref{fig:multipi}A and D is very similar to those in Figure\ref{fig:multim}. Although the linear fitting gives an slope index of $0.23$, it looks a bit steeper. Different thing is, the peak ratios distribute near randomly. Although part of the points may drifts due to the elliptical effect and background noise, basically the peak ratio stays steady. Nevertheless, there exists a raised corner on the upper left(Figure\ref{fig:multipi}C), so it is plausible that binaries which have low tidal potential are easier to grow higher flares instead. Tracing back to the previous discussion, we think the constraint to the peak power of flares may exist and is supplied partly by tidal force. Under a constraint, there will be excessive free energy that is stored in starspot, and the nano-flares are supplied to expand the flare duration. At a fixed flare temperature, the energy is actually an indicator to flare area, so the rise of flare energy in Figure\ref{fig:multipi}A may also be a result of widespread re-connection caused by multiple nano-bursts. However, the actual mechanism is complex and needs more evidence. 

\section{Conclusion}

In this research, we designed and constructed a set of procedures to automatically recognize, extract flare signals from light curves and calculate flare energy. To avoid influences from the complexity of LCs caused by elliptical effect, starspots, and other long-period modulations, we calculated the first-order difference (adjacent point-to-point difference) of the LC. Points exhibiting sharp positive increments in the difference array were identified as the onset of flare rise phases. Then gaussian-convoluted flux is utilized to trace the start and the end of flare candidates centering on the rise point. The potential flares are passed to a filter that consists of several rules to eliminate fake signals, each of them contains multiple parameters that adjust the strictness of filter. This procedure of flare extracting is not only capable for single stars, but also for eclipse binary systems. We modify the flare calculation raised by \cite{pietras2022statistical}, taking the synthetic luminosity in eclipse binaries into account. We applied this program to parts of eclipse binaries in TESS EBs catalog which are also observed by Gaia Dr3, 1330 objects of the whole sample of 3420 carry 9090 flare events, and the averaged flare energy is $5.26\times 10^{35}\;erg$.

We obtain the $T_{eff}$, $\log{g}$, and $M/H$ of each components in binaries from \cite{gaia3online}, and derive masses and radii following \cite{torres2010accurate}. Error propagation is estimated with Monte Carlo method, and the parameters of both primary and secondary components are tested in every statistical relations. Basically, relations derived by the primary component are similar to those derived by the secondary component. The majority of TESS EBs objects is solar-liked, and the flare rates among host stars rise from A- to M-type stars. The whole catalog and flared objects both locate on the MS.

The frequency distribution of flares is $dN/dE\sim -1.68 \pm 0.05$, coinciding with the most active single G-dwarfs. The duration and energy ratio $\tau/E$ differs in different objects, but the envelope of all flares roughly forms $\tau/E\sim 1$. Along host star mass rises, flare energy also increases, the peak ratio of flares decreases, while the e-folding duration keeps steady. These patterns conflict with theoretical law of $\tau \sim E^{1/3}B^{-5/3}$, indicating the universal exist of nano-flares in binaries. Flares are basically irrelevant with $R_{O}$ when consider the coupling between mass and $R_{O}$, which suggests that the convection in the atmosphere on binary stars is not dominated by pure rotation. We also estimate the eccentricity of objects using eclipse properties given by \cite{TESSEBs}, and further calculated the max tidal potential $\Pi$. The eccentricity does not influence the flares, but $\Pi$ shows a slightly positive correlation with them. In detail, the peak ratio seems to be higher at lower $\Pi$, and the energy increases with rising $\Pi$. So there is a plausible inference that the tidal force constrains the max power of flare burst in binary systems. In conclusion, nano-flares may exist universally in binary magnetic activities and the continuous heating leads to longer cooling time of coronal loops, and are supplied by the excessive energy due to the tidal constraint to the peak power of main flare. However, this deduction is superficial and more evidence is needed in the future.

\begin{acknowledgments}

 This work was supported by the Science Foundation of Yunnan Province (Nos. 202503AP140013, 202501AS070055, 202401AS070046, 202401AW070004), the International Partnership Program of the Chinese Academy of Sciences (No. 020GJHZ2023030GC), the China MannedSpace Program with grant no. CMS-CSST-2025-A16 and the Yunnan Revitalization Talent Support Program. 
 
\end{acknowledgments}

%% For this sample we use BibTeX plus aasjournalv7.bst to generate the

\bibliography{sample701}{}
\bibliographystyle{aasjournalv7}



\end{document}